\documentclass[11pt]{article}

\usepackage[preprint]{acl}

\usepackage{times}
\usepackage{latexsym}
\usepackage{multirow}
\usepackage{array}
\usepackage{tabularx}
\usepackage{makecell}
\usepackage{siunitx}
\usepackage[table]{xcolor}
\usepackage[T1]{fontenc}
\usepackage[utf8]{inputenc}

\usepackage{microtype}

\usepackage{inconsolata}

\usepackage{graphicx}
\usepackage{amsmath}
\usepackage{booktabs}

\title{A Framework for Legal-Intent-Aware Retrieval and Agentic Source Selection}

\author{
  Xiuping Zhu$^{1}$ \quad
  Ehsan Shareghi$^{2}$ \quad
  Faramarz Fekri$^{1}$ \\
  $^{1}$Georgia Institute of Technology \\
  $^{2}$University College London \\
  \texttt{xzhu439@gatech.edu} \\
  \texttt{ehsan.shareghi@ucl.ac.uk} \\
  \texttt{faramarz.fekri@ece.gatech.edu}
}

\begin{document}
\maketitle

\begin{abstract}
Retrieving legal sources supporting a query is a problem of relevance rather than similarity. The correct source supplies a specific proposition required by the query. Effective legal retrieval requires identifying multiple implicit source needs, locating sparse proposition cues within long contexts, and distinguishing relied-upon precedents from cases that merely restate the same doctrine. Motivated by these challenges, we introduce \textbf{LIRAS}, a \textbf{L}egal-\textbf{I}ntent-aware \textbf{R}etrieval and \textbf{A}gentic Source \textbf{S}election framework. For each query, LIRAS constructs a structured representation (e.g., highlighting potential legal intents in the query) that guides two components: an \emph{intent-aware retrieval branch} that issues one focused query per intent to improve candidate recall, and an \emph{intent-guided agentic post-selection module} that proposes and verifies candidates against each intent. LIRAS exceeds the best official systems from two consecutive legal case retrieval competitions by $6.2$ and $6.7$ micro-$F_1$ points, with agent rules transferred unchanged. When applied to other legal source retrieval settings, the same framework improves multiple retrieval metrics over strong published and reproduced baselines. Ablations show that the gains arise primarily from the harness rather than from unstructured model judgment, as the same model provides no meaningful improvement without the framework.\footnote{Our code and data will be released with publication.}

\end{abstract}

\section{Introduction}
\label{sec:intro}

Legal argument runs on authority. A judicial decision supports each step of its reasoning by citing the prior cases that established the rules it applies (e.g., a compliance question is answered by the specific clause that governs it). Retrieving these sources automatically is a core capability for legal drafting support, citation recommendation, and retrieval-augmented legal assistants \citep{zhong2020nlplegal,lewis2020rag}. Since language models hallucinate legal authority at high rates \citep{dahl2024hallucination}, an assistant is only as trustworthy as the retrieval that grounds it.

The obstacles are that the
correct target supplies a specific proposition the query depends on, and relying only on high semantic similarity could mislead. Moreover, depending on the information need, the relevant authority may be either an earlier source of a rule or a later precedent that \emph{applies} it.
The difficulty compounds when one query expresses several needs at once, each identified by a few sentences that the query's global topic could dilute. 


Existing systems largely treat the query as one unit, whether a whole-document representation \citep{chalkidis2020legalbert,li2023sailer}, a graph over cases \citep{tang2024caselink}, or a bag of query--candidate features \citep{curran2024propositions}, with language models employed to compress, extract, or re-rank. Such systems do not explicitly represent which authorities a query needs or what each authority should support. Moreover, LLMs often both assess the evidence and select the final results, making performance sensitive to the model and its calibration.


We introduce \textbf{LIRAS}, a \textbf{L}egal-\textbf{I}ntent-aware \textbf{R}etrieval and \textbf{A}gentic Source \textbf{S}election framework that addresses both gaps through a shared legal-intent representation and a harness-owned decision process built around it. 
The system processes a query case in multiple stages. First, given a query the system predicts pairs of propositions and the needed authorities for each. Then, each pair is turned into its own retrieval request to form a high-recall candidate pool for the whole query. The pool is then ranked with a conventional feature-ensemble scorer to get an initial prediction set. Finally, the selected set is revised again based on the pairs produced in the first stage, candidate by candidate according to their relevance to the query. 

Across multiple legal retrieval benchmarks --COLIEE~\citep{goebel2024coliee, kano2025coliee}, CLERC~\citep{hou2025clerc}, and LegalBench-RAG-mini~\citep{pipitone2024legalbenchrag} -- LIRAS improves multiple retrieval metrics over published and reproduced baselines. Our controlled analysis holding the language model, candidate band, and calibration budget fixed, shows that the gains in performance arise from the novel intent decomposition step, targeted verification, and harness-owned decisions rather than LLM judgments alone. We will discuss these in further detail in Section~\ref{sec:experiments} and Section~\ref{sec:analysis}.  

    


\section{Related Work}
\label{sec:related}

\paragraph{Legal case and evidence retrieval.}
Legal case retrieval spans lexical, neural, knowledge-aware, and graph-based approaches \citep{feng2024lcrsurvey}, with COLIEE providing a recurring benchmark for case-law retrieval and entailment \citep{rabelo2022coliee,goebel2024coliee,kano2025coliee}. Neural approaches have adapted representation learning of long legal documents through domain-specific pretraining \citep{chalkidis2020legalbert}, paragraph-level interaction \citep{shao2020bertpli}, structural sections \citep{li2023sailer}, and citation or case graphs \citep{tang2024caselink}. Other work introduces more explicit legal structure into matching: legal-element models identify specialized facts \citep{deng2024elements}, KELLER reformulates cases into legally grounded sub-facts \citep{deng2024keller}, and proposition-based features characterize the roles of citation contexts \citep{curran2024propositions}. What remains missing is a persistent, per-authority representation of the sought proposition that can guide both candidate retrieval and final selection.

\paragraph{LLMs in retrieval pipelines.}
Language models have been incorporated into retrieval pipelines as dense encoders \citep{karpukhin2020dpr,chen2024bgem3}, sequence-to-sequence re-rankers \citep{nogueira2020monot5}, and generators of hypothetical documents for query expansion \citep{gao2023hyde}. \citet{Han2026LegalCitation} trains language models to produce reasoning for citations which is then used for guiding a more accurate retrieval. Query decomposition provides a complementary way to improve recall by replacing a complex information need with several focused searches. Existing methods decompose difficult queries into descriptive clues routed to multiple retrievers \citep{lin2023decomposing} or into sub-questions whose retrieved results are merged and re-ranked \citep{ammann2025decomposition}. However, these decompositions primarily organize retrieval and are not retained as explicit criteria for deciding which candidates cover the whole query.

\begin{figure*}[t]
    \centering
    \includegraphics[
        width=\textwidth
    ]{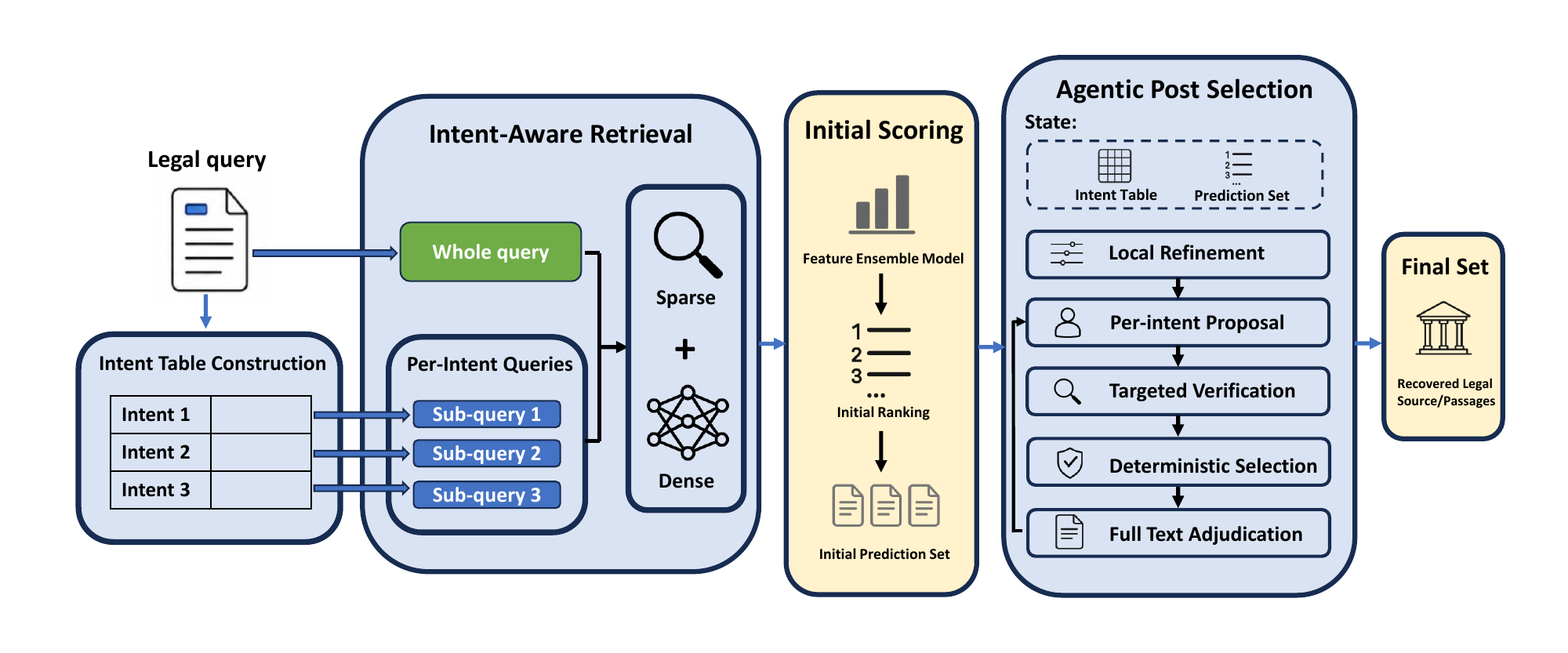}
    \caption{
        Overview of LIRAS. A shared legal-intent table
        (Section~\ref{sec:intent-table}) guides both Intent-Aware Retrieval
        (Section~\ref{sec:slot-retrieval}) and Intent-Guided Agentic
        Post-Selection (Section~\ref{sec:agentic-selection}). Initial
        Candidate Scoring (Section~\ref{sec:scoring}) provides the preliminary
        ranking and prediction set. Blue panels denote LIRAS components.
    }
    \label{fig:pipeline}
\end{figure*}

\paragraph{Agentic LLM systems.}
Agentic language-model systems organize inference as a sequence of reasoning steps and interactions with tools or external information. ReAct interleaves reasoning traces with actions and observations \citep{yao2023react}; Self-RAG trains a model to retrieve, assess evidence, and critique its generations through reflection tokens \citep{asai2024selfrag}; and CRITIC uses tool feedback to validate and revise model outputs \citep{gou2024critic}. Complementary work casts deliberate reasoning as planning over an entailment graph with a learned world model \citep{xiong2025deliberate}, and regulates search-augmented reasoning through the estimated utility of additional evidence \citep{xiong2026scaling}. Such external grounding is important because intrinsic self-correction without reliable feedback can fail to improve, or even degrade, reasoning \citep{huang2024selfcorrect}. What remains underexplored is a selection architecture in which the language model provides evidence-grounded assessments while a separate, deterministic procedure retains authority over the final decisions.

\section{Task Formulation}
\label{sec:task}

We study \emph{legal citation and evidence retrieval} as our test beds. Defined formally, given a query text $q$ that relies on external legal sources and a corpus $\mathcal{D}$, the task is to return the items $\mathcal{Y}^{*}_q \subset \mathcal{D}$ the query actually relies on. The defining property of this family is its relevance notion. The correct target is not the document most similar to the query but the source whose own holding, provision, or language supplies a specific proposition the query depends on. 
We consider three instantiations of the task:

\paragraph{\raisebox{.5pt}{\textcircled{\raisebox{-.9pt} {1}}}
 Multi-authority citation recovery.}
The query is a complete legal decision with citations suppressed: each citation string is replaced by a placeholder marker, which together with its surrounding text forms a citation slot. The system must return the set of all cited cases, which could be several per query and of unknown count. The evaluation metrics are set precision, recall, and $F_1$. In this setting one authority may be cited at many slots, one slot may cite several authorities, and identifying evidence is scattered across slots.

\paragraph{\raisebox{.5pt}{\textcircled{\raisebox{-.9pt}{2}}} Single-citation retrieval.}
The query is the local context around one removed citation; exactly one document is relevant, and the system returns a ranked list evaluated using recall at several cutoffs.

\paragraph{\raisebox{.5pt}{\textcircled{\raisebox{-.9pt}{3}}} Targeted provision retrieval.}
The query is an explicit question about what a contract or policy permits, requires, or defines; the targets are the passages that supply the requested provision, returned as a ranked list of passages, evaluated using precision and recall at several cutoffs. The relevant target is a passage within a document rather than the document as a whole.


The three settings differ in whether the query expresses one or multiple source needs, whether those needs are explicit in the query, whether the retrieval targets are documents or passages, and whether the system returns a set or a ranked list.


Our primary focus in the paper is the multi-authority citation recovery scenario but we also use the single-citation and targeted-provision settings to evaluate whether the resulting intent-aware retrieval and selection mechanisms transfer across settings.

\section{Method}
\label{sec:method}

We introduce \textbf{LIRAS}, a \textbf{L}egal-\textbf{I}ntent-aware \textbf{R}etrieval and \textbf{A}gentic \textbf{S}election framework. LIRAS represents the query's citation intents explicitly, capturing \emph{which authority the query needs and for which legal proposition}. These intents are extracted once and reused in two complementary components: (1) an \textbf{intent-aware retrieval branch}, which issues one focused request per intent to improve candidate recall, and (2) an \textbf{intent-guided agentic post-selection} module, which evaluates retrieved candidates against the same intents and refines the final prediction set.

Figure~\ref{fig:pipeline} provides an overview of the four-stage pipeline. First, \emph{Legal-Intent Table Construction} identifies the authorities required by the query and their associated propositions. Second, \emph{Intent-Aware Retrieval} converts each table entry into a retrieval request and merges the results with a standard whole-query hybrid retriever to form a high-recall candidate pool. Third, \emph{Initial Candidate Scoring} ranks the pool with a conventional feature-ensemble scorer and produces an initial prediction set. Fourth, \emph{Intent-Guided Agentic Post-Selection} uses the same intent table to revise the predictions candidate by candidate. The whole-query retriever and scorer are standard infrastructure, while the intent table and the two intent-guided components are our contributions (blue shades in the figure). The remainder of this section describes the four components in Figure~\ref{fig:pipeline}.

\subsection{Legal-Intent Table Construction}
\label{sec:intent-table}

The citation slots of Section~\ref{sec:task} carry the query's needs, but in a noisy, redundant surface form: one authority may be cited at many slots, one slot may cite several authorities, and the evidence identifying an authority is scattered. We therefore summarize the slots into a set of \emph{legal intents} $\mathcal{I}(q) = \{i_1, \dots, i_m\}$: one structured profile per distinct required authority, capturing the specific proposition the query relies on. The objective the rest of the pipeline pursues is then \emph{per-intent satisfaction}: find, for each intent, a candidate $d$ that satisfies it, written $d \models i_k$, whose own holding, provision, or text supplies the proposition the query relies on.

The intent table serves as a shared memory that both components read. It is constructed once per query and remains unchanged after that. A profiling function $g$ reads all slot contexts jointly and emits $\mathcal{I}(q)$. The slot-to-intent mapping is many-to-many, given that repeated citations will be summarized into one intent, and a string citation may yield several. Each profile records what the contexts reveal about the required authority, such as partial case name, reporter citation, court, judge, and year. The profile also contains a one-to-two-sentence statement of the cited proposition. An example generated intent table is shown in Table~\ref{tab:app-intent-example}.

\subsection{Intent-Aware Retrieval}
\label{sec:slot-retrieval}

This proposed component addresses candidate recall. A cited authority may have weak surface similarity to the query as a whole: an authority is chosen for its legal function, and the few sentences that motivate any single citation are diluted by the query's global topic, so gold authorities often sit deep in a whole-query ranking. Redaction removes the citation string but leaves the surrounding evidence intact. As a result, each intent profile retains partial identifying information, allowing retrieval to focus on a single intent rather than the whole query.

Each legal intent is issued as a separate retrieval query. The resulting per-intent lists are merged into an intent-aware ranking and combined through reciprocal rank fusion \citep{cormack2009rrf} with a whole-query sparse--dense hybrid ranking to form \(C_q\). The two branches are complementary: whole-query retrieval captures global case similarity, whereas intent-aware retrieval targets authorities supported by localized evidence. The intent branch therefore affects pool membership, while each candidate's reciprocal rank in the intent-aware ranking is passed to the scoring layer as a feature (Section~\ref{sec:scoring}) to inform subsequent ordering.

\subsection{Initial Candidate Scoring}
\label{sec:scoring}

After retrieval, each candidate $d \in \mathcal{C}_q$ is scored and re-ranked by a feature-based ensemble adapted from \citet{curran2024propositions}. The ensemble combines lexical and dense retrieval scores, proposition-alignment features, and rank-based signals, augmented with the intent-derived reciprocal-rank feature from Section~\ref{sec:slot-retrieval}. It outputs a relevance score $s(q,d)$ and an initial prediction set for subsequent refinement.

Because the downstream agentic stages must check many candidates inside a single context, the query and each of the top-ranked candidate judgments are additionally compacted once into a short four-part \emph{case summary}: background and procedural posture, the legal issues, the court's reasoning including the statutes and tests it applies, and the disposition. This summarization is what Steps~1 and~2 of Section~\ref{sec:agentic-selection} read in place of full judgments; only Step~4 returns to raw case text. Summary fields, source-document limits, and caching are described in Appendix~\ref{app:impl}.

\subsection{Intent-Guided Agentic Post-Selection}
\label{sec:agentic-selection}

The second proposed component, LIRAS's \emph{intent-guided agentic post-selection module}, refines the initial predictions from Section~\ref{sec:scoring}. Intent-aware retrieval improves recall, but the initial ranking still contains high-ranking cases that discuss similar doctrine without serving the required citation role, while true authorities remain buried.

The agent treats selection as an iterative decision process over an
explicit state \(S_q^{\,t}\), comprising the currently selected
authorities \(\mathcal{Y}_q^{\,t}\), unresolved intents
\(\mathcal{I}_{q,\mathit{unresolved}}^{\,t}\), and frontier candidates
awaiting examination \(\mathcal{C}_{q,\mathit{frontier}}^{\,t}\):
\begin{equation}
\begin{aligned}
S_q^{\,t+1}
&= \operatorname{Agent}\bigl(S_q^{\,t}\bigr), \\
S_q^{\,t}
&= \bigl(
\mathcal{Y}_q^{\,t},\;
\mathcal{I}_{q,\mathit{unresolved}}^{\,t},\;
\mathcal{C}_{q,\mathit{frontier}}^{\,t}
\bigr).
\end{aligned}
\label{eq:agent-state}
\end{equation}

\paragraph{Step 0: Local refinement.}
A local refinement pass first re-examines predictions near the scorer's decision boundary. After controlled threshold relaxation introduces per-query and per-candidate fallback cases, a language model performs two complementary evidence-based checks: a rejector filters weak fallback pairs, while an acceptor recovers near-miss candidates whose intent-specific evidence supports inclusion. Both gates are conservative: the rejector drops a pair only at high confidence, and the acceptor admits one only at a still higher confidence and only from the top of the ensemble ranking. This produces a stronger initial selection set for the frontier cycle that follows.

Every threshold in this step and in Steps~1--4 is a fixed constant selected on the official train split and frozen before test evaluation. Appendix~\ref{app:impl} lists the deployed values for all stages.

\paragraph{Step 1: Per intent proposal.}
The proposer reads the query summary, the complete intent table from Section~\ref{sec:intent-table}, and the case summaries of Section~\ref{sec:scoring} for the top-$k$ candidates in the scorer's ranking. For each intent $i$, it returns a best candidate, an alternate candidate, and a graded proposal fit $f_{\mathrm{P}}(d,i)$ for the proposed pair, or NONE to abstain. All intents of a query are judged in a single call, so the model must reason separately over each intent, compare candidates across the whole table, and abstain when none is suitable; one candidate may serve several intents. Each proposal is stored with its assigned intent or intents (prompt in Appendix~\ref{app:prompts}).

\paragraph{Step 2: Targeted verification.}
Each proposed candidate not already in the prediction set is verified against its assigned intent using the candidate summary. The verifier answers three checks independently.

The first check separates the authority from cases that merely share its doctrine. A general rule is recited by many judgments, but the query relies on one case for one proposition, so the check asks whether the candidate is \emph{itself} that source rather than another decision stating the same rule. This is the distinction the initial ranking cannot make, since both kinds of case are topically close to the query.

The second check asks whether distinctive anchors align, such as the statute section, procedural posture, remedy, or facts named in the intent; the third asks whether the profile metadata, such as court, judge, and era, is affirmatively consistent. Each returns YES, NO, or UNCLEAR, allowing the verifier to mark insufficient information as uncertainty rather than treating it as support. 

We denote the resulting three-label tuple from these checks by $\mathbf{c}(d,i)$. The verifier returns $\mathbf{c}(d,i)$ together with a fit score $f_{\mathrm{V}}(d,i)$ indicating how likely the candidate is to be the cited case, but it makes no accept-or-reject decision. Appendix~\ref{app:prompts} gives the exact wording and Appendix~\ref{app:qualitative} traces one candidate end to end.

\paragraph{Step 3: Deterministic selection.}
A fixed rule makes every decision from $f_{\mathrm{P}}$, $f_{\mathrm{V}}$, and $\mathbf{c}$ alone. The pair $(d,i)$ is added when $f_{\mathrm{P}}(d,i) \ge \tau_{\mathrm{P}}$, $f_{\mathrm{V}}(d,i) \ge \tau_{\mathrm{V}}$, and at least two of the three labels in $\mathbf{c}(d,i)$ are YES, subject to a cap of $n_{\max}$ additions per query. These fixed thresholds define the decision policy and are transferred unchanged across evaluation settings; Appendix~\ref{app:impl} provides the deployed values.

\paragraph{Step 4: Full text adjudication.}
Proposals accepted in Step~3 into the prediction set are final and are not examined again. This step operates only on residual proposals that Step~3 does not accept. Each undergoes two further checks. Passage selection, prompts, and the resulting addition counts are given in Appendices~\ref{app:impl},~\ref{app:prompts}, and~\ref{app:coliee-agent}.

(i)~\emph{Grounded reverification.}
The candidate is reassessed using raw case text rather than the summary. Passages are selected from the full document by overlap with the assigned intent and its citation-slot contexts, under a fixed character budget. A language model reads them against the intent, returning an identity verdict, a source-role label separating the authority relied upon from a case with related but unrelied-upon content, an anchor judgment, and a graded score $f_{\mathrm{G}}(d,i)$. This can resolve cases left uncertain in Step~2 because the candidate summary may omit the specific passage needed to verify the citation.

\begin{table*}[t]
    \centering
    \small
    \renewcommand{\arraystretch}{1.12}
    \setlength{\tabcolsep}{2pt}
    \resizebox{\textwidth}{!}{%
    \begin{tabular}{l l l l l
        S[table-format=1.4,detect-weight=true]
        S[table-format=1.4,detect-weight=true]
        S[table-format=1.4,detect-weight=true]}
        \toprule
        \textbf{System}
        & \textbf{Query}
        & \textbf{Retrieval}
        & \textbf{Selection}
        & \textbf{Models}
        & {\textbf{P}} & {\textbf{R}} & {\textbf{$F_1$}} \\
        \midrule
        \multicolumn{8}{l}{\textit{Official submissions}} \\[-2pt]
        NOWJ & LLM propositions & Octen + E5-Mistral & MLP + adaptive cutoff & \shortstack[l]{Flan-T5-XL; Octen-8B;\\E5-Mistral-7B} & 0.4235 & 0.4206 & 0.4220 \\
        JNLP & Citation propositions & BM25 & MPNet features + RF & T5; MPNet & 0.4341 & 0.3931 & 0.4126 \\
        SIL & Citation contexts & BM25 & MiniLM ensemble & MiniLM & 0.4186 & 0.3600 & 0.3871 \\
        mezza & Head--tail text & BM25+ & GTE cross-encoder & GTE-ModernBERT & 0.3161 & 0.3429 & 0.3289 \\
        INTIT & Legal metadata & Sparse & XGBoost on metadata & Gemma-3-27B & 0.3249 & 0.3086 & 0.3165 \\
        DU & Text + sections & BM25 + SBERT & LightGBM features & SBERT & 0.2945 & 0.3366 & 0.3141 \\
        UA & Text + summaries & TF-IDF $\to$ BM25 & LLM vote + T5 & \shortstack[l]{Llama-3.3-70B; Qwen3-32B;\\Nemotron-9B; T5} & 0.2038 & 0.3851 & 0.2666 \\
        UCD-CS & Structural abstraction & BM25 + BGE-M3 & MonoT5 + SaulLM & \shortstack[l]{DeepSeek; SaulLM-7B;\\MonoT5; BGE-M3} & 0.2480 & 0.2834 & 0.2645 \\
        UAlbany & Suppression contexts & $n$-gram BM25 + expansion & Dynamic threshold & Llama-3.3-70B & 0.2130 & 0.2611 & 0.2346 \\
        AIIRLab & Distilled summaries & ft-MPNet (MaxSim) & LoRA-Qwen & \shortstack[l]{Llama-3.1-8B; Qwen2.5-7B;\\MPNet} & 0.2642 & 0.1063 & 0.1516 \\
        \addlinespace[2pt]
        \multicolumn{8}{l}{\textit{Ours, post-competition}} \\[-2pt]
        \rowcolor{gray!4}
        Baseline & Citation contexts & BM25 + BGE-M3 & Feature ensemble & BGE-M3 & 0.4697 & 0.4114 & 0.4386 \\
        \rowcolor{gray!11}
        \textbf{LIRAS} & \textbf{Intent table} & \textbf{Hybrid + intent expansion} & \textbf{Ensemble + agentic selection} & \textbf{BGE-M3; gpt-5.4-nano} & {\bfseries 0.5485} & {\bfseries 0.4331} & {\bfseries 0.4840} \\
        \bottomrule
    \end{tabular}}
    \caption{COLIEE Task~1, 2026 test set: official submissions and our post-competition systems (official micro-averaged metrics). Rows include the top six teams by $F_1$ and every further team using an LLM. \emph{Models} lists every pretrained language model, encoder or generative, in each team's best run.}
    \label{tab:coliee-2026}
\end{table*}

\begin{table*}[t]
    \centering
    \small
    \renewcommand{\arraystretch}{1.12}
    \setlength{\tabcolsep}{2pt}
    \resizebox{\textwidth}{!}{%
    \begin{tabular}{l l l l l
        S[table-format=1.4,detect-weight=true]
        S[table-format=1.4,detect-weight=true]
        S[table-format=1.4,detect-weight=true]}
        \toprule
        \textbf{System}
        & \textbf{Query}
        & \textbf{Retrieval}
        & \textbf{Selection}
        & \textbf{Models}
        & {\textbf{P}} & {\textbf{R}} & {\textbf{$F_1$}} \\
        \midrule
        \multicolumn{8}{l}{\textit{Official submissions}} \\[-2pt]
        JNLP & Citation propositions & BM25 & FFN + threshold & T5; SAILER & 0.3042 & 0.3735 & 0.3353 \\
        UQLegalAI & Case text & BM25 case--charge graph & CaseLink GNN & E5-Mistral-7B & 0.2908 & 0.3019 & 0.2962 \\
        AIIRLab & LLM summaries & ft-MPNet & Top-5 cutoff & Mistral-7B; MPNet & 0.2040 & 0.2319 & 0.2171 \\
        NOWJ & Structured summaries & BGE-M3 & 3-ranker vote & \shortstack[l]{Qwen2.5; BGE-M3;\\LLM2Vec} & 0.1670 & 0.2445 & 0.1984 \\
        OVGU & Fragment propositions & Per-fragment BM25+ & Judge-citation rerank & Phi-4; Qwen2.5-32B & 0.1743 & 0.1313 & 0.1498 \\
        \addlinespace[2pt]
        \multicolumn{8}{l}{\textit{Ours, post-competition}} \\[-2pt]
        \rowcolor{gray!4}
        Baseline & Citation contexts & BM25 + BGE-M3 & Feature ensemble & BGE-M3 & 0.3566 & 0.3215 & 0.3381 \\
        \rowcolor{gray!11}
        \textbf{LIRAS} & \textbf{Intent table} & \textbf{Hybrid + intent expansion} & \textbf{Ensemble + agentic selection} & \textbf{BGE-M3; gpt-5.4-nano} & {\bfseries 0.4452} & {\bfseries 0.3676} & {\bfseries 0.4027} \\
        \bottomrule
    \end{tabular}}
    \caption{COLIEE Task~1, 2025 test set: the best official run per
        team and our post-competition systems (official micro-averaged
        metrics). Every agent rule in the LIRAS row is transferred
        frozen from 2026. \emph{Models} lists every pretrained
        language model, encoder or generative, in each run.}
    \label{tab:coliee-2025}
\end{table*}

(ii)~\emph{Adversarial critique.} A second reader is instructed to falsify the claimed match rather than confirm it, checking for a wrong court, era, or case name, for the candidate merely applying or quoting another authority, and for generic doctrinal overlap or mismatched posture. It returns a verdict and a confidence $\kappa(d,i)$.

The final rule is fixed and conjunctive: $(d,i)$ is added only if reverification returns MATCH \emph{and} the critique returns UPHOLD with $\kappa(d,i) \ge \tau_{\kappa}$. Using both checks keeps this stage conservative and helps maintain high precision.

Termination of the loop is driven by intent coverage. An intent leaves the frontier when its authority is accepted or its candidate set is exhausted; the loop ends when no active intents remain.

\section{Experiments}
\label{sec:experiments}

\subsection{Experimental Setup}
\label{sec:setup}

\paragraph{Benchmarks.}
Our primary benchmark is \textbf{COLIEE Task~1}, which instantiates the multi-authority citation-recovery setting of Section~\ref{sec:task}. The 2026 edition contains 2{,}001 training and 400 test queries over corpora of 7{,}708 and 1{,}848 candidate cases, respectively; the test set contains 1{,}750 gold citation pairs. Systems are evaluated using document-level micro-averaged precision, recall, and $F_1$.
 
To evaluate cross-year transfer, we additionally use the COLIEE 2025 test set, containing 400 queries and 1{,}714 gold pairs. The scoring ensemble is trained on the corresponding 2025 training data, while all agentic decision rules are transferred unchanged from 2026.

Beyond COLIEE, we evaluate on \textbf{CLERC} \citep{hou2025clerc}, using its 2{,}851 indirect single-citation test queries, and \textbf{LegalBench-RAG-mini} \citep{pipitone2024legalbenchrag}, containing 776 contract and privacy-policy queries across four sub-benchmarks. We follow the original document-level CLERC evaluation and the flat LegalBench-RAG retrieval setting, including its chunking, embedding model, and character-overlap metric, without document routing or filename signals.

\paragraph{System instantiation.} 
Our COLIEE baseline combines BM25 \citep{robertson2009bm25} and dense retrieval through reciprocal rank fusion, followed by the feature-ensemble scorer in Section~\ref{sec:scoring}. The CLERC baseline is a BM25--DPR hybrid with a temporal filter, while the LegalBench-RAG baseline reproduces the original flat-retrieval pipeline with the same chunking and embedding model. LIRAS augments each baseline by issuing one hybrid sub-query per extracted intent and fusing the resulting rankings into the candidate pool. The intent profiler, candidate summarizer, and all agentic stages use the same model, gpt-5.4-nano. Local refinement is applied only on COLIEE because it operates on the feature-ensemble predictions; the subsequent agentic post-selection steps use fixed rules and transferred unchanged across benchmark years and task settings. As controls without the harness, we evaluate direct pointwise selection using either raw candidate text or candidate summaries, while keeping the model and candidate band fixed and removing all the agentic post-selection stages.

To test whether the framework depends on this particular model, we additionally substitute open-weight executors both as the generator of the intent branch and as the executor of the agentic stages, and rerun the corresponding controls.

\subsection{Main Results}
\label{sec:results-main}

\paragraph{Multi-authority citation recovery.} On \textbf{COLIEE}, Tables~\ref{tab:coliee-2026} and~\ref{tab:coliee-2025} compare LIRAS with the official leaderboards. LIRAS reaches precision/recall/$F_1$ of $.5485/.4331/.4840$ on 2026 and $.4452/.3676/.4027$ on 2025, exceeding the winning submissions by $+6.2$ and $+6.7$ percentage points in micro-$F_1$, respectively. All agent parameters are transferred from 2026 to 2025; only the feature ensemble is fitted on the corresponding official training split.

\begin{table}[t]
\centering
\footnotesize
\renewcommand{\arraystretch}{1.08}
\setlength{\tabcolsep}{3pt}
\resizebox{\columnwidth}{!}{%
\begin{tabular}{lccccc}
\toprule
\textbf{System} & \textbf{R@5} & \textbf{R@10} & \textbf{R@100} & \textbf{R@1K} & \textbf{nDCG@10} \\
\midrule
\multicolumn{6}{l}{\textit{CLERC paper (document-level, indirect)}} \\[-1pt]
BM25 & -- & 11.7 & 27.8 & 48.3 & 5.40 \\
ColBERTv2 (zero-shot) & -- & 2.2 & 7.1 & 17.6 & 1.05 \\
DPR (zero-shot) & -- & 4.9 & 13.1 & 26.2 & 2.24 \\
BGE en v1.5 (zero-shot) & -- & 7.7 & 23.2 & 42.4 & 3.43 \\
E5 v2 (zero-shot) & -- & 8.4 & 24.3 & 42.3 & 3.67 \\
Contriever (zero-shot) & -- & 9.3 & 24.8 & 41.4 & 4.22 \\
ft-BERT DPR & -- & 18.6 & 40.9 & 63.1 & 11.59 \\
ft-LegalBERT DPR (reported) & -- & 23.2 & 46.9 & 68.5 & \textbf{14.67} \\
\quad checkpoint (reproduced) & -- & 17.6 & 41.5 & 65.8 & 9.95 \\
\midrule
\multicolumn{6}{l}{\textit{Ours}} \\[-1pt]
BM25 + DPR hybrid (baseline) & 17.6 & 24.9 & 50.5 & 69.7 & 13.36 \\
+ intent expansion & 18.4 & 25.9 & \textbf{52.0} & \textbf{71.4} & 13.84 \\
\textbf{+ agentic selection (full)} & \textbf{18.9} & \textbf{26.3} & \textbf{52.0} & \textbf{71.4} & 14.06 \\
\bottomrule
\end{tabular}}
\caption{CLERC indirect test set. All agent rules are transferred frozen from COLIEE 2026. Bold marks the best value in each column (including ties), and ``--'' marks metrics not reported in the CLERC paper.}
\label{tab:clerc}
\end{table}

\begin{table}[t]
\centering
\footnotesize
\renewcommand{\arraystretch}{1.08}
\setlength{\tabcolsep}{3pt}
\resizebox{\columnwidth}{!}{%
\begin{tabular}{lccccc}
\toprule
\textbf{System} & \textbf{P@1} & \textbf{R@1} & \textbf{R@2} & \textbf{R@8} & \textbf{R@64} \\
\midrule
\multicolumn{6}{l}{\textit{LegalBench-RAG paper}} \\[-1pt]
Naive chunks, no rerank$^\dagger$ & 9.2 & 8.5 & 13.6 & 31.9 & 63.5 \\
RCTS + Cohere rerank & 6.1 & 4.0 & 8.8 & 24.3 & 61.1 \\
RCTS, no rerank (paper best) & 6.4 & 4.9 & 9.2 & 26.3 & 62.2 \\
Per-cell envelope & 10.9 & 8.8 & 14.5 & 34.4 & 69.5 \\
\midrule
\multicolumn{6}{l}{\textit{Ours (matched flat setting)}} \\[-1pt]
Paper pipeline (reproduced) & 9.8 & 7.4 & 12.9 & 31.2 & 65.4 \\
+ intent expansion & \textbf{14.2} & \textbf{9.8} & 16.2 & 33.8 & \textbf{71.9} \\
\textbf{+ agentic selection (full)} & \textbf{14.2} & \textbf{9.8} & \textbf{17.8} & \textbf{34.8} & \textbf{71.9} \\
\bottomrule
\end{tabular}}
\caption{LegalBench-RAG-mini ALL average under the official
character-overlap metric. \emph{Envelope} is the per-cell maximum over
the paper's four configurations; bold marks each column's best value,
including ties. $^\dagger$ marks ALL recomputed as the equal-weight
mean of the reported per-dataset rows.}
\label{tab:lbr}
\end{table}

\paragraph{Single-citation retrieval.} On \textbf{CLERC}, Table~\ref{tab:clerc} shows that LIRAS attains R@5/10/100/1K of $18.9/26.3/52.0/71.4$ and nDCG@10 of $14.06$ with all agent rules transferred frozen from COLIEE. It exceeds the benchmark paper's best reported system by $+3.1$ R@10, $+5.1$ R@100, and $+2.9$ R@1K; nDCG@10 improves over our reproducible baseline from $13.36$ to $14.06$ but remains below the reported in-domain fine-tuned DPR result of $14.67$.

\paragraph{Targeted provision retrieval.} On \textbf{LegalBench-RAG-mini}, Table~\ref{tab:lbr} reports P@1 of $14.2$ and R@1/2/8/64 of $9.8/17.8/34.8/71.9$ for the full system. These values exceed the benchmark paper's per-cell envelope at all five ALL cutoffs; relative to our reproduced pipeline, the largest change is R@64 from $65.4$ to $71.9$, while agentic selection further raises R@2 from $16.2$ to $17.8$ and R@8 from $33.8$ to $34.8$ after intent expansion.

\section{Analysis}
\label{sec:analysis}

\subsection{COLIEE Results in Context}
\label{sec:analysis-coliee}

The official systems in Tables~\ref{tab:coliee-2026} and~\ref{tab:coliee-2025} use heterogeneous retrieval pipelines and model inventories, so they provide performance context rather than a controlled comparison. Our non-generative baseline already exceeds the best official submission in both years, while every subsequent language-model stage uses the same model. We therefore use the matched comparisons in Table~\ref{tab:coliee} to assess the contributions of LIRAS.

\begin{table*}[t]
\centering
\setlength{\tabcolsep}{5pt}
\begin{tabular}{l ccc ccc}
\toprule
 & \multicolumn{3}{c}{\textbf{COLIEE 2026}}
 & \multicolumn{3}{c}{\textbf{COLIEE 2025}} \\
\cmidrule(lr){2-4} \cmidrule(lr){5-7}
\textbf{System} & P & R & $F_1$ & P & R & $F_1$ \\
\midrule
\multicolumn{7}{l}{\textit{Deployed framework
(all stages gpt-5.4-nano)}} \\[-1pt]
ensemble (hybrid pool)
    & .4697 & .4114 & .4386 & .3566 & .3215 & .3381 \\
+ intent expansion
    & .4877 & .4320 & .4582 & .3886 & .3594 & .3734 \\
+ local refinement
    & \textbf{.5489} & .4171 & .4740 & .4447 & .3541 & .3943 \\
+ per-intent propose--verify
    & .5477 & .4269 & .4798 & .4440 & .3635 & .3997 \\
\textbf{+ full-text adjudication (final)}
    & .5485 & .4331 & \textbf{.4840}
    & \textbf{.4452} & .3676 & \textbf{.4027} \\
\midrule
\multicolumn{7}{l}{\textit{Harness controls from the intent-expansion entry above}} \\[-1pt]
direct pointwise (raw text)
    & .4811 & .4366 & .4578 & .3834 & \textbf{.3681} & .3756 \\
direct pointwise (summaries)
    & .4785 & \textbf{.4451} & .4612 & .3829 & .3664 & .3745 \\
\bottomrule
\end{tabular}
\caption{COLIEE Task~1 ablations. Each row is an independent configuration; `$+$' adds one component to the row above. The 2025 agentic rules are transferred unchanged from 2026. Harness controls retain the model and candidate band but remove the structured decision process.}
\label{tab:coliee}
\end{table*}

\subsection{Component Contributions}
\label{sec:analysis-components}

As shown in Table~\ref{tab:coliee}, intent expansion and agentic post-selection address different bottlenecks. Focused intent queries raise pool micro-R@100 from $.811$ to $.835$ on 2026 and from $.830$ to $.855$ on 2025 by recovering authorities whose identifying evidence is localized in a few citation contexts. The branch does not depend on the proprietary generator: citation profiles written by Qwen2.5-7B or Llama-3.1-8B yield first-stage gains whose intervals exclude zero from R@50 outward (Appendix~\ref{app:executor}). Local refinement then corrects predictions near the ensemble's decision boundary.

Per-intent proposal and verification improve selection within the expanded pool. On 2026, the gain over local refinement is statistically supported (95\% CI $[+.0013,+.0108]$), and the proposer identifies 166 gold authorities from ranks 6--20, about three times as many as direct prompting over the same band. Full-text adjudication adds a further gain by reserving raw-evidence analysis for unresolved proposals. The same pattern holds on 2025 under transferred rules, with positive intervals for propose--verify ($[+.0014,+.0100]$) and the cumulative gain after adjudication ($[+.0036,+.0137]$). These gains also survive substitution of the executor, using the open-weight Qwen2.5-14B (Appendix~\ref{app:executor}).

\subsection{Harness Controls and Decision Behavior}
\label{sec:analysis-structure}

The control rows in Table~\ref{tab:coliee} show that neither pointwise variant produces a statistically significant gain in either year. By contrast, the complete structured module improves $F_1$ by $+.0258$ from the same 2026 intent-expansion starting point. The gain therefore does not arise merely from applying the model to more candidates. The same holds when the control itself uses an open-weight executor: Qwen2.5-14B also yields no significant gain in either year, at several times the call budget (Appendix~\ref{app:executor}).

LIRAS instead assigns candidates to source-specific intents, verifies each assignment using structured criteria, and leaves final decisions to deterministic rules. The model supplies local evidence judgments rather than directly controlling the output set. Intent coverage also provides a non-oracle stopping condition; on COLIEE 2026, the candidate frontier is exhausted after the first complete selection round.

\subsection{Transfer across Years and Task Settings}
\label{sec:analysis-transfer}

On COLIEE 2025, the unchanged agentic rules retain their gains despite a refitted ensemble, indicating limited dependence on year-specific score scales.

CLERC tests transfer from multi-authority set prediction to single-citation ranking. Without CLERC-side agent rules tuning, both intent expansion and agentic selection improve R@10, with 95\% confidence intervals of $[+0.28,+1.68]$ and $[+0.14,+0.74]$, respectively. The smaller nDCG change suggests that LIRAS is more effective at recovering deeply ranked gold cases than at optimizing their exact top-rank position.

LegalBench-RAG further shifts to passage retrieval. Intent expansion contributes most of the deeper-recall gain by aligning the question with the legal language of the target provision, while agentic selection mainly improves shallow cutoffs within the retrieved pool.

On CLERC and LegalBench-RAG, the intent table becomes a single-row interface, with the same agentic post-selection steps applied to benchmark-specific retrieval units. The results support transfer of LIRAS’s per-intent operations, although the relative contributions of retrieval and post-selection remain benchmark-specific.

\section{Conclusion}
\label{sec:conclusion}

We presented LIRAS, which represents a query's source needs as a legal-intent table reused for retrieval and selection. Intent expansion issues focused queries to improve candidate coverage, while intent-guided post-selection assigns and verifies candidates against individual needs under deterministic decision rules. LIRAS exceeds the best official COLIEE systems from two consecutive years and improves multiple retrieval metrics on two additional benchmarks. These results indicate that explicit intent representations and harness-controlled evidence assessment support retrieval across target granularities and output protocols.

\section*{Limitations}

Our primary COLIEE results are post-competition evaluations on released test sets rather than blind submissions. Since the feature ensemble was refit for each year, the cross-year experiment establishes transfer of the selection policy rather than of the entire pipeline. Some components are evaluated more narrowly than their design permits: the coverage loop terminates after a single round on COLIEE 2026, and the intent table contains only one row for CLERC and LegalBench-RAG. These settings therefore do not stress multi-round or multi-intent behavior. Finally, because the intent table is model-extracted, extraction errors can propagate to all downstream stages. We do not directly evaluate the accuracy or completeness of the extracted intent tables, so their contribution is assessed only through downstream retrieval and selection performance. Our evidence is also limited to English-language case law, contracts, and privacy policies.

\bibliography{custom}

\appendix

\section{Implementation Details}
\label{app:impl}

\paragraph{Retrieval and indexing.}
All corpora are indexed at passage level. The sparse channel is BM25 (Pyserini/Lucene); the dense channel serves in-domain embeddings from a GPU inference server backed by an ANN vector store. On COLIEE, queries are expanded through their own passages: each citation-context window and each intent sub-query is issued against both channels, per-passage result lists are merged by reciprocal rank fusion, and the sparse and dense rankings are fused with weights $0.5$ (sparse) and $2.0$ (dense) at RRF constant $30$, all selected once on training data. The intent branch is fused into the pool with weight $0.5$ and additionally exports each candidate's reciprocal rank as a scoring feature. Long legal passages are truncated to a maximum query-term count before BM25 search to avoid pathological queries.

\paragraph{Scoring ensemble (COLIEE).}
The scorer follows the published feature-ensemble recipe: 27 hand-crafted lexical, semantic, and structural features per query--candidate pair, plus our intent-rank feature (28 total), scored by an ensemble of three MLPs and three random forests with fixed seeds, trained only on the official training split of the evaluated year. Per-query selection uses the ensemble score with trained thresholds and per-query/per-candidate fallbacks.

\paragraph{Candidate summarization.}
Before the agentic stages, the query and every candidate appearing in the union of the per-query top-20 ensemble rankings are summarized once into four fields: \emph{background} (parties, facts, procedural posture), \emph{issues} (the legal questions before the court), \emph{reasoning} (how the court reasoned, including the statutes and tests applied), and \emph{conclusion} (disposition and any certified question). The summarizer reads up to $24{,}000$ characters of the source document; the rendered summary is truncated to $2{,}500$ characters inside the Step-1 and Step-2 prompts. Summaries are cached per document and reused across queries. They are produced after scoring and are not features of the scorer, so they affect neither $s(q,d)$ nor the initial prediction set.

\paragraph{Agent configuration.}
Every agent stage runs gpt-5.4-nano at temperature $1.0$ with decision caching. No language model is trained or fine-tuned, and no inference-time language-model call receives gold labels. Step-0 local refinement operates on the fallback pairs admitted by threshold relaxation (per-query selection threshold $.59$, fallback minimum score $.34$): the rejector drops a fallback pair when it returns REJECT at confidence $\ge .75$, while the acceptor admits an unselected candidate only when that candidate lies at the top of the ensemble ranking (score $\ge .55$, rank $\le 2$ among the query's top-10) \emph{and} the model returns ACCEPT at confidence $\ge .85$. Further deployed constants: proposal band $k{=}20$ candidate summaries; one best and one alternate proposal per intent with graded fit; targeted verification of the top-4 unselected proposals per query; Step-3 rule \emph{accept iff} pick fit $\ge 70$ \emph{and} verify fit $\ge 70$ \emph{and} at least $2$ of $3$ checklist items are YES, with at most $2$ additions per query; full-text adjudication is routed only to residual proposals with fit $\ge 50$, reads up to eight ${\sim}1{,}300$-character passages selected by intent and slot-context term overlap (at most 6{,}500 characters including the case header), and accepts only proposals whose raw-text reverification survives, whose grounding verdict is MATCH, and whose adversarial critique returns UPHOLD at a confidence above a train-selected threshold. Coverage bookkeeping retires an intent once matched above threshold or once its candidates are exhausted (statuses COVERED / FINDABLE / ABSENT). All thresholds are selected on the official training split and frozen before test evaluation; frozen prediction sets and rules are stored with SHA-256 manifests. The core proposal, verification, and selection rules are reused unchanged on COLIEE 2025, CLERC, and LegalBench-RAG; intent profiling, retrieval units, and output handling are adapted to each benchmark.

\paragraph{Transfer instantiations.}
On CLERC the module runs over the top-20 pooled documents per query and promotions are inserted below the retained leader (leader-preserving rank insertion); on LegalBench-RAG it runs over the top-20 chunks, so additions can affect only the shallow cutoffs. The intent-profiling call is adapted per setting (citation-slot windows on COLIEE; the single removed-citation context on CLERC; the question itself on LegalBench-RAG); every downstream stage consumes the resulting table unchanged.

\section{Prompts}
\label{app:prompts}

The prompts below present normalized versions of the deployed instruction templates. Their input--output structure and decision criteria are preserved, while terminology, line wrapping, and formatting are standardized for exposition. Each prompt is issued as a structured-output call; output fields are noted after the prompt where not part of the text.

\paragraph{Legal-intent table construction.}
{\footnotesize\begin{verbatim}
The query is a legal judgment whose citations
to other cases were replaced with
<FRAGMENT_SUPPRESSED>. Below are the numbered
text windows around EVERY suppressed marker.
Read through ALL of them before answering.
Each window reveals the cited case it
surrounds; different windows may point to the
SAME case (output it once) or to different
cases. Output one entry per DISTINCT cited
case you can identify -- you decide how many.
For each, capture whatever the text reveals
(leave blank if absent) and write a focused
1-2 sentence description of that case's
facts/holding AS DESCRIBED in the query,
enough to retrieve that specific case. Do NOT
invent details.
\end{verbatim}}
[fields: per-intent partial case name, reporter citation, court, judge, year, proposition]

\paragraph{Local refinement: fallback rejector.}
{\footnotesize\begin{verbatim}
Conservative quality control for legal
citation retrieval. The query case has cited
cases replaced by <FRAGMENT_SUPPRESSED>. You
receive the query's citation contexts and one
candidate case added only by a candidate-side
fallback rule. Reject only if highly confident
the candidate is NOT one of the cited cases.
Keep if it could plausibly be cited. Similar
topic alone is not enough; the candidate
should plausibly supply a cited legal
proposition or case identity. Return a short
rationale, a decision, and a confidence from 0
to 1.
\end{verbatim}}

\paragraph{Local refinement: near-miss acceptor (pick).}
{\footnotesize\begin{verbatim}
You are a legal citation expert. A query case
has several suppressed citations. Given the
query summary, the propositions it cites, and
20 candidate cases (each summarised), identify
which candidates are the ACTUAL cited
authorities -- the specific cases a writer
would cite at these points. Pick a candidate
only if the candidate itself is the authority
relied upon for a specific proposition
(statute section, sub-rule, posture, remedy).
Do NOT pick a candidate merely for stating the
same common doctrine; many cases recite the
same rule, but only one is relied upon here.
Do not favor a candidate solely because of its
initial rank.
Return candidate numbers ranked most-likely
cited first; empty if none.
\end{verbatim}}

\paragraph{Local refinement: near-miss acceptor (verify).}
{\footnotesize\begin{verbatim}
Strict legal-citation verifier. A query cites
a suppressed authority for specific
propositions; a candidate has been PROPOSED as
one of them. KEEP only if the candidate itself
is the authority relied upon for the proposition,
anchored by something distinctive (specific statute
section/sub-rule, unusual holding, distinctive
facts/posture, pinpointed passage). REJECT if
it has only generic doctrinal overlap, is one
of many equivalent cases, or lacks a
query-specific anchor. When in doubt, REJECT -- false
confirmations are worse than false rejections.
\end{verbatim}}

\paragraph{Step 1: per-intent proposal.}
{\footnotesize\begin{verbatim}
You are a legal citation expert. A query
judgment cites several suppressed authorities;
each INTENT below is a profile of one distinct
cited case (who cited it, for which specific
proposition), extracted from the query. For
EACH intent, examine ALL 20 candidate
summaries and name the BEST candidate and one
ALTERNATE candidate (the runner-up you
seriously weighed), each with a fit score
0-100, or NONE if no candidate plausibly is
that cited case.
Rules: reason to the BEST FIT -- the cited
case need not restate the proposition
verbatim. Compare at least two candidates
before answering each intent. Different
intents may resolve to the same or different
candidates. Do not favor a candidate solely
because of its initial rank.
A candidate that merely recites the same
common doctrine is not necessarily the cited
authority: prefer the candidate that is itself
relied upon for the intent, as indicated by a
matching statute section, sub-rule, posture,
facts, or remedy. Use NONE freely
when the cited case is absent.
\end{verbatim}}

\paragraph{Step 2: targeted verification.}
{\footnotesize\begin{verbatim}
A query judgment cites a suppressed authority
for the specific proposition(s) in INTENT
below (a profile extracted from the query). A
candidate case has been proposed as that cited
authority. Judge the match on its merits --
neither confirmation nor rejection is the
safer answer. Answer each check independently:
  holding_is_proposition: is the candidate
    itself the authority relied upon for the
    intent's proposition (YES), or is it only
    related through doctrine that many cases
    state (NO)?
    UNCLEAR if the summary cannot tell.
  anchor_match: do specific anchors align --
    statute section/sub-rule, procedural
    posture, remedy, or distinctive facts
    named in the intent? YES/NO/UNCLEAR.
  metadata_match: do court/judge/era in the
    intent profile fit the candidate?
    YES/NO/UNCLEAR (YES only if affirmatively
    consistent, NO only if contradicted).
Then give fit: 0-100, how likely this
candidate IS the cited case (50 = genuinely
unsure). The cited case need not restate the
proposition verbatim.
\end{verbatim}}

\paragraph{Step 4(i): grounded reverification.}
The candidate is reassessed using raw case text rather than the curated
summary used in Step~2. The system retrieves passages relevant to the
assigned intent and citation-slot contexts, then applies the Step~2
checklist together with the following grounding request:
{\footnotesize\begin{verbatim}
Determine whether CANDIDATE is the actual
authority hidden by a suppressed citation in
QUERY, for the specified INTENT. Read the
candidate's header and retrieved full-text
passages. Determine whether the candidate is
the authority relied upon for this intent rather
than a case with only related doctrinal content.
Do not require verbatim wording. Return:
identity: MATCH / NOT_MATCH / UNCERTAIN;
source_role: RELIED_UPON_AUTHORITY /
  RELATED_BUT_NOT_RELIED_UPON / UNCLEAR;
anchor: whether distinctive metadata, facts,
  posture, statute, or remedy align;
score: 0-100 probability this exact candidate
  is one of the suppressed citations.
\end{verbatim}}

\paragraph{Step 4(ii): adversarial critique.}
{\footnotesize\begin{verbatim}
Act as an adversarial citation-identity
auditor. The first reader claims a candidate
is a suppressed cited authority. Try to
falsify that claim: check for wrong
court/year/name, merely applying or quoting
another authority, generic doctrinal
similarity, and mismatched facts/posture. Then
return a final verdict and confidence. Uphold
a match when the evidence survives the attack.
\end{verbatim}}

\paragraph{Coverage assessment (termination).}
{\footnotesize\begin{verbatim}
A query judgment cites several suppressed
authorities. For each UNRESOLVED INTENT below
(a profile of one cited case that the pipeline
has not yet confidently matched), decide its
status using the query's currently SELECTED
cases and the best match scores found so far:
  COVERED -- one of the SELECTED cases
    plausibly IS this cited authority
    (name/court/era/proposition consistent),
    it was just not scored.
  FINDABLE -- none of the selected cases is
    this authority, AND the profile has
    concrete identifying detail (name,
    citation, court+judge, specific statute
    section) that a deeper search of the
    candidate pool could plausibly match.
  ABSENT -- the authority is almost surely not
    among available candidates: the profile is
    generic doctrine many cases state, or
    prior search already scored every
    plausible candidate low.
Be decisive; FINDABLE should mean clearly
under-evidenced AND plausibly present.
\end{verbatim}}

\paragraph{Direct pointwise selection (no-harness control).}
{\footnotesize\begin{verbatim}
The query is a legal judgment whose citations
to other cases were replaced with
<FRAGMENT_SUPPRESSED>. Decide whether the
candidate case is one of the query's
suppressed cited cases (a 'noticed' case the
query relies on). Answer YES or NO with a
confidence 0-100.
\end{verbatim}}

\section{Qualitative Pipeline Example}
\label{app:qualitative}

This section traces one successful recovery from the COLIEE 2026 test
set. The example is selected post hoc for exposition, but the reported scores
and categorical judgments are transcribed from the cached, label-free inference
artifacts. Gold labels were consulted only after the prediction set had been
frozen to confirm the outcome. For query \texttt{012696}, the profiler consolidated 14 suppressed
citation markers into the nine legal intents in
Table~\ref{tab:app-intent-example}. Descriptions are lightly shortened for
space without changing their identifying cues or propositions.

\begin{table*}[t]
\centering
\small
\renewcommand{\arraystretch}{1.10}
\setlength{\tabcolsep}{4pt}
\begin{tabular}{c p{0.24\textwidth} p{0.65\textwidth}}
\toprule
\textbf{Intent} & \textbf{Extracted identity cues} & \textbf{Required proposition} \\
\midrule
1 & Federal Court of Appeal
  & Statutory notice is mandatory and jurisdictional, subject only to
    consent or de facto notice; adjournment for later service is unavailable. \\
2 & D.L.R.\ (4th) 193
  & Factors governing the standard of review of an administrative decision. \\
3 & Court of Appeal; false school-leaving certificate
  & The false certificate did not affect the admissibility of other family
    members and did not license lying about immaterial matters. \\
4 & Trial Division
  & Removing a vested sponsorship right does not necessarily violate
    fundamental justice. \\
5 & \emph{Collier}, supra
  & Paragraph 117(9)(d) excludes family-class dependants consciously omitted
    from an application for permanent residence. \\
6 & Federal Court of Appeal; Strayer J.A.
  & The ultra vires inquiry asks whether delegated legislation is authorized
    by the statute and conforms to an authorized purpose. \\
7 & Federal Court; Kelen J.
  & A detailed analysis concluding that paragraph 117(9)(d) is not ultra
    vires its enabling statute. \\
8 & Shore J.
  & Contrast case in which the applicant did not know, upon arrival in
    Canada, that he was the father of a child left behind. \\
9 & \emph{De} [partially suppressed]; Kelen J.
  & Certified question asking whether paragraph 117(9)(d) violates Charter
    s.~7 by depriving liberty or security contrary to fundamental justice. \\
\bottomrule
\end{tabular}
\caption{Generated legal-intent table for COLIEE 2026 query
\texttt{012696}. Joint profiling consolidates repeated citation slots while
retaining both authority-identification evidence and the proposition for
which each authority is required.}
\label{tab:app-intent-example}
\end{table*}

\paragraph{Post-selection decision trace.}
Candidate \texttt{000130} was not in the entry prediction set. The following
trace shows the externally emitted judgments that led to its addition for
Intent~5. The trace reports the structured outputs consumed by the decision
rules.

\begin{enumerate}
    \item \textbf{Per-intent proposal.} The proposer assigned candidate
    \texttt{000130} to Intent~5 with fit 95, identifying it as
    \emph{Collier} and linking it to non-disclosure of dependants under
    paragraph 117(9)(d).

    \item \textbf{Summary-level verification.} The verifier returned fit 74,
    with \texttt{holding=UNCLEAR}, \texttt{anchor=YES}, and
    \texttt{metadata=NO}. The candidate therefore remained unresolved rather
    than being accepted from summary evidence alone.

    \item \textbf{Grounded reverification.} Intent- and slot-matched passages
    from the candidate's raw text contained the statement that
    ``s.~117(9)(d) is intended to exclude family members who were consciously
    excluded.'' The grounded reader returned \texttt{identity=MATCH},
    classified the candidate as the authority relied upon for the intent,
    with \texttt{anchor=YES} and score 92.

    \item \textbf{Adversarial critique.} A second reader attempted to falsify
    the match and returned \texttt{UPHOLD} at confidence 88 because the
    candidate tied the same provision to the same conscious-nondisclosure
    proposition.

    \item \textbf{Deterministic outcome.} The frozen full-text rule admitted
    the pair, changing the query's prediction set from
    \{\texttt{004555}, \texttt{077557}\} to
    \{\texttt{000130}, \texttt{004555}, \texttt{077557}\}. Candidate
    \texttt{000130} is one of the query's five gold authorities.
\end{enumerate}

The trace illustrates both sides of the design. The intent table prevents the
candidate from being judged against the query's immigration topic in general,
while the staged gates prevent a strong proposal score from directly becoming
an addition. The candidate is accepted only after its raw text identifies the
same authority, statutory anchor, and relied-upon proposition and the match
survives an independent critique.

\section{Detailed Results}
\label{app:results}

\subsection{COLIEE: First-Stage Retrieval}
\label{app:coliee-retrieval}

Table~\ref{tab:app-pool} reports pool recall of each retrieval configuration on both test years, measured on the ranked candidate pool before any selection.

\begin{table}[h]
\centering
\small
\setlength{\tabcolsep}{3.5pt}
\resizebox{\columnwidth}{!}{%
\begin{tabular}{lccccc}
\toprule
\textbf{configuration} & R@5 & R@10 & R@20 & R@50 & R@100 \\
\midrule
\multicolumn{6}{l}{\textit{COLIEE 2026 test (1{,}750 gold pairs)}} \\[-1pt]
BM25 only & .2903 & .4154 & .5503 & .6926 & .7794 \\
Dense only & .2869 & .4017 & .5360 & .7057 & .7994 \\
Hybrid (RRF) & .2989 & .4240 & .5537 & .7120 & .8114 \\
+ intent expansion & .3063 & .4383 & .5857 & .7509 & .8354 \\
\midrule
\multicolumn{6}{l}{\textit{COLIEE 2025 test (1{,}714 gold pairs)}} \\[-1pt]
BM25 only & .2865 & .4160 & .5426 & .6937 & .7940 \\
Dense only & .2923 & .4300 & .5811 & .7404 & .8215 \\
Hybrid (RRF) & .3040 & .4463 & .5963 & .7503 & .8296 \\
+ intent expansion & .3302 & .4848 & .6424 & .7760 & .8553 \\
\bottomrule
\end{tabular}}
\caption{First-stage pool micro-recall on COLIEE; hybrid beats both single channels at every cutoff on both years, and intent expansion lifts every cutoff further.}
\label{tab:app-pool}
\end{table}

\subsection{COLIEE: Executor Substitution}
\label{app:executor}

We substitute the proprietary executor with open-weight models in the two places
it is used: as the \emph{generator} of the citation-profile retrieval branch, and
as the \emph{executor} of the agentic selection stages.

\paragraph{Retrieval branch.}
Table~\ref{tab:app-branch} reports first-stage pool recall on COLIEE 2026 when
the citation profiles are generated by an open model instead. Because
branch-score distributions differ across generators, we select the branch weight
and RRF $k$ for each model using the same training-side protocol. Qwen2.5-7B and
Llama-3.1-8B both yield intervals excluding zero from R@50 outward, recovering a
majority of the deployed branch's deeper-recall gain; Saul-7B does not improve
over the hybrid. Two additional analyses indicate that the gains depend on
query--profile correspondence: rotating the query-to-ranking assignment (same
weight, same rank distribution, correspondence destroyed) is negative for every
generator, and for the gold pairs Qwen newly pulls into the top 100, their median
rank is 16 in the Qwen branch, compared with 124 in the hybrid ranking. Branch
usefulness does not track profile volume or standalone recall---Qwen fuses at
least as well as Llama from half the profiles and lower standalone recall.

\begin{table}[h]
\centering
\small
\setlength{\tabcolsep}{3.5pt}
\resizebox{\columnwidth}{!}{%
\begin{tabular}{lcccccc}
\toprule
\textbf{profile generator} & R@10 & R@20 & R@50 & R@100 & R@200 & \shortstack{standalone\\R@100} \\
\midrule
hybrid only (no branch) & .3989 & .5286 & .6886 & .7920 & .8651 & -- \\
\midrule
gpt-5.4-nano (deployed) & .4149$^*$ & .5514$^*$ & .7269$^*$ & .8200$^*$ & .8943$^*$ & .7486 \\
Qwen2.5-7B & .4023 & .5337 & .7046$^*$ & .8091$^*$ & .8754$^*$ & .6040 \\
Llama-3.1-8B & .4017 & .5286 & .7091$^*$ & .8086$^*$ & .8749$^*$ & .6423 \\
Saul-7B & .3954 & .5280 & .6960$^*$ & .7977 & .8663 & .3994 \\
\bottomrule
\end{tabular}}
\caption{Citation-profile branch on COLIEE 2026 by generator, each at its own
development-selected weight and RRF $k$. $^*$ marks a query-bootstrap 95\%
interval on the delta over the hybrid that excludes zero. The final column is the
profile ranking alone, without the hybrid.}
\label{tab:app-branch}
\end{table}

\paragraph{Agentic selection.}
Table~\ref{tab:app-executor} substitutes the executor of the agentic stages,
from the deployed entry states of $.4740$ (2026) and $.3943$ (2025), with every
decision rule transferred unchanged from the 2026 calibration. Under the frozen
2026 rules, the tested 7--8B executors do not improve over the 2026 entry state:
propose--verify reaches $.4748$ with Qwen2.5-7B and $.4734$ with Llama-3.1-8B,
both with intervals containing zero, and allowing each executor its own
development-selected rule does not change this ($.4759$ and $.4746$). On 2026,
Qwen2.5-14B produces a supported improvement only after the complete agentic
chain; on 2025, propose--verify already improves over the entry state, with
adjudication providing a further gain. On 2026, replacing one stage while the
others remain deployed is null in either direction ($+.0019$ for propose--verify
alone, $+.0023$ for adjudication applied to the deployed model's proposals),
whereas in the chained configuration the adjudication step makes its additions
at $.550$ precision, against $.444$ when it adjudicates proposals it did not
itself produce.

\begin{table}[h]
\centering
\small
\setlength{\tabcolsep}{3.5pt}
\resizebox{\columnwidth}{!}{%
\begin{tabular}{llcccc}
\toprule
& & \multicolumn{2}{c}{\textbf{COLIEE 2026}} & \multicolumn{2}{c}{\textbf{COLIEE 2025}} \\
\cmidrule(lr){3-4} \cmidrule(lr){5-6}
\textbf{executor} & \textbf{stage} & $F_1$ & 95\% CI & $F_1$ & 95\% CI \\
\midrule
\multicolumn{2}{l}{entry} & .4740 & -- & .3943 & -- \\
\midrule
gpt-5.4-nano & propose--verify & .4798 & $[+.0013,+.0108]$ & .3997 & $[+.0014,+.0100]$ \\
             & \quad + adjudication & \textbf{.4840} & -- & \textbf{.4027} & $[+.0036,+.0137]$ \\
Qwen2.5-14B & propose--verify & .4759 & $[-.0014,+.0056]$ & .4012 & $[+.0027,+.0116]$ \\
            & \quad + adjudication & \textbf{.4799} & $[+.0011,+.0109]$ & \textbf{.4036} & $[+.0045,+.0145]$ \\
Qwen2.5-7B & propose--verify & .4748 & $[-.0012,+.0031]$ & -- & -- \\
Llama-3.1-8B & propose--verify & .4734 & $[-.0028,+.0018]$ & -- & -- \\
\bottomrule
\end{tabular}}
\caption{Agentic selection under substituted executors, with all decision rules
transferred unchanged from the 2026 calibration. Intervals are query bootstraps
of the delta over the entry state of the same year; the cumulative interval for
the deployed system on 2026 is omitted because its published interval is for the
adjudication stage alone ($[+.0012,+.0077]$). Bold marks the complete chain for
each executor.}
\label{tab:app-executor}
\end{table}

\paragraph{Direct pointwise control under the same executor.}
The controls of Section~\ref{sec:analysis-structure} remove the harness while
holding the model, candidate band, and calibration budget fixed. Repeating them
with the open executor gives the same conclusion
(Table~\ref{tab:app-executor-control}): none of the four Qwen2.5-14B cells
yields an interval excluding zero, although each issues roughly $8{,}000$
pointwise calls against about $1{,}500$ for the chained agentic configuration
that does gain. Where the open control does fire at volume---$137$ additions on
2025---it does so at $.204$ to $.241$ precision, at or below the break-even
precision at which an addition stops improving micro-$F_1$.

\begin{table}[h]
\centering
\small
\setlength{\tabcolsep}{3.5pt}
\resizebox{\columnwidth}{!}{%
\begin{tabular}{llcccc}
\toprule
& & \multicolumn{2}{c}{\textbf{COLIEE 2026}} & \multicolumn{2}{c}{\textbf{COLIEE 2025}} \\
\cmidrule(lr){3-4} \cmidrule(lr){5-6}
\textbf{executor} & \textbf{representation} & $F_1$ & 95\% CI & $F_1$ & 95\% CI \\
\midrule
\multicolumn{2}{l}{entry (intent expansion)} & .4582 & -- & .3734 & -- \\
\midrule
gpt-5.4-nano & raw text & .4578 & -- & .3756 & -- \\
             & summaries & .4612 & -- & .3745 & -- \\
Qwen2.5-14B & raw text & .4584 & $[-.0006,+.0013]$ & .3749 & $[-.0039,+.0070]$ \\
            & summaries & .4581 & $[-.0010,+.0011]$ & .3778 & $[-.0014,+.0103]$ \\
\bottomrule
\end{tabular}}
\caption{Direct pointwise selection without the harness, by executor. Intervals
are query bootstraps of the delta over the intent-expansion entry state of the
same year. No cell is significant for either executor.}
\label{tab:app-executor-control}
\end{table}

\paragraph{Protocol.}
For retrieval-branch controls, the open model replaces the intent-profile
generator, with branch-fusion parameters selected on a training-side development
split. For agentic and pointwise controls, the intent tables and candidate
summaries remain those produced by the deployed model, and only the executor is
replaced. All tabulated agentic decision rules remain frozen; the only
executor-specific calibration is the explicitly reported 7--8B diagnostic. The
open models are served locally at temperature $0$ for the retrieval branch and
at the harness temperature for the agentic stages, matching the deployed
configuration. Because the deployed model's parameter count is undisclosed, this
experiment evaluates open-model transfer rather than size-matched capacity.

\subsection{COLIEE: Agent Stage Statistics}
\label{app:coliee-agent}

\paragraph{Additions and precision.}
On COLIEE 2026, per-intent propose--verify makes 34 additions at $.500$ precision under the frozen Step-3 rule (development split: entry $F_1$ $.4925 \to .5000$); full-text adjudication adds a further 18 pairs at $.611$ test precision against $.655$ on the training-side audit (484 selected proposals, 317 gold). On COLIEE 2025 under the unchanged rules the two stages add pairs at $.42$ and $.58$ precision respectively. The direct pointwise control from the same entry makes its additions at $.211$ (raw text) and $.295$ (summaries) precision on 2026 and $.246$/$.218$ on 2025; its uncalibrated variant is zero-to-negative on both years.

\paragraph{Coverage-controller funnel.}
Using the intent table as a live evidence ledger, the coverage controller re-exposes only under-evidenced, identifier-bearing intents, subject to the addition budget. On COLIEE 2026, the remaining candidate frontier was exhausted after the first selection round, so no additional round was required.

\paragraph{Scorer-removal control.}
Replacing the feature ensemble with a raw fused-RRF pseudo-score (per-query normalized, thresholds train-calibrated) reduces the entry from $.4740$ to $.3337$, and the agent chain then finishes at $.3416$. These results show that the agent complements rather than replaces a competent initial scorer. The agent's additions still run at $.500$ precision (13/26) from this degraded entry, matching the deployed chain, so the addition-precision discipline is a property of the harness rather than of entry quality.

\subsection{CLERC: Supporting Statistics}
\label{app:clerc-detail}

All learned choices were fixed on the disjoint direct set (1{,}498 queries) before a single evaluation on the indirect test set. The retrieval configuration was selected by grid search on a seeded half of the direct set and validated on the held-out half (R@10/R@100/R@1K/nDCG@10 $= 25.50/50.87/70.63/13.91$; validation above the selection split, with no observed selection-to-validation degradation). On the indirect set, the intent expansion's gains are R@10 $+0.98$ $[+0.28,+1.68]$ with $\Delta$MRR@10 $+0.32$ $[+0.11,+0.52]$; the agentic stage's paired deltas are R@10 $+0.42$ $[+0.14,+0.74]$, R@5 $+0.49$ $[-0.04,+1.02]$, and nDCG@10 $+0.22$ $[-0.01,+0.44]$, with 68 queries improved, 158 harmed, and 2{,}625 unchanged; the promotions recover deeply ranked gold documents, while the displacements move already-shallow gold by one or two positions, so both recall and nDCG rise. The proposer examined 30{,}436 hydrated candidates and proposed 6{,}545 documents with zero API failures; accepted promotions run at $7.5\%$ gold precision against a one-gold-in-2{,}851 task, roughly $3\times$ the candidate-band base rate. All runs retrieve over the full released collection (23{,}711{,}597 passages spanning 1{,}785{,}648 documents) and score the complete set of 2{,}851 indirect single-removed test queries with document-level metrics under MaxP passage-to-document aggregation, matching the original protocol. Our evaluation of the released checkpoint produced a different result from the paper's printed row, so Table~\ref{tab:clerc} reports both values.

\subsection{LegalBench-RAG: Full Curves and Per-Dataset Results}
\label{app:lbr-detail}

Tables~\ref{tab:app-lbr-recall} and~\ref{tab:app-lbr-precision} report the complete ALL-average curves at every cutoff the benchmark defines; Table~\ref{tab:app-lbr-datasets} breaks out the four sub-benchmarks. Of the 56 per-dataset cells (4 datasets $\times$ 7 cutoffs $\times$ \{P, R\}), the full framework wins 56/56 against the paper's best configuration and 41/56 against the per-cell envelope; the 15 exceptions are 13 of the 14 ContractNLI cells --- every ContractNLI envelope entry is inherited from the naive-chunking configuration, which is far stronger than the paper's own best configuration on that sub-benchmark --- plus MAUD R@1 and R@2. At the ALL level the framework exceeds the envelope at every recall cutoff and at 6 of 7 precision cutoffs (P@64: 2.13 vs.\ 2.27). The complete run requires no task-specific model training and incurs only a few U.S.\ dollars of API cost.

\paragraph{Aggregation of the reference rows.} The benchmark's released harness weights every query within a sub-benchmark equally and every sub-benchmark at $0.25$, so a configuration's ALL row must equal the equal-weight mean of its four per-dataset rows. This holds for the paper's RCTS tables (its Tables 5 and 7), whose printed ALL rows we quote unchanged, but not for its naive-chunking table (its Table 4), whose printed ALL row disagrees with its own per-dataset rows at every cutoff --- printed R@1/R@8/R@64 $=3.37/34.51/76.39$ against row means of $8.48/31.86/63.49$, and printed P@1 $=2.40$ against a row mean of $9.23$. For that configuration we therefore report the recomputed means, marked $\dagger$ in Table~\ref{tab:lbr}. A second discrepancy is confined to a single cell: the paper's Table 6 otherwise duplicates its Table 5 but lists MAUD R@4 as $5.59$ rather than $4.59$; we retain the larger value in the envelope.

\begin{table}[h]
\centering
\small
\setlength{\tabcolsep}{3pt}
\resizebox{\columnwidth}{!}{%
\begin{tabular}{lccccccc}
\toprule
\textbf{system} & @1 & @2 & @4 & @8 & @16 & @32 & @64 \\
\midrule
paper best config & 4.94 & 9.19 & 16.90 & 26.30 & 37.06 & 49.71 & 62.22 \\
paper envelope & 8.83 & 14.45 & 22.80 & 34.35 & 44.23 & 57.01 & 69.48 \\
ours: repro & 7.44 & 12.94 & 20.62 & 31.20 & 42.46 & 53.71 & 65.38 \\
+ intent expansion & 9.75 & 16.15 & 23.18 & 33.78 & 46.61 & 61.98 & 71.93 \\
+ agentic post-sel. & \textbf{9.75} & \textbf{17.81} & \textbf{24.68} & \textbf{34.76} & \textbf{46.97} & \textbf{61.98} & \textbf{71.93} \\
\bottomrule
\end{tabular}}
\caption{LegalBench-RAG-mini ALL Recall@$K$ at every benchmark cutoff.}
\label{tab:app-lbr-recall}
\end{table}

\begin{table}[h]
\centering
\small
\setlength{\tabcolsep}{3pt}
\resizebox{\columnwidth}{!}{%
\begin{tabular}{lccccccc}
\toprule
\textbf{system} & @1 & @2 & @4 & @8 & @16 & @32 & @64 \\
\midrule
paper best config & 6.41 & 6.16 & 5.76 & 4.36 & 3.09 & 2.15 & 1.45 \\
paper envelope & 10.86 & 10.35 & 8.55 & 6.56 & 4.83 & 3.41 & 2.27 \\
ours: repro & 9.77 & 8.67 & 7.27 & 5.95 & 4.32 & 2.92 & 1.92 \\
+ intent expansion & 14.21 & 12.38 & 9.28 & 7.11 & 5.02 & 3.43 & 2.13 \\
+ agentic post-sel. & \textbf{14.21} & \textbf{12.99} & \textbf{9.76} & \textbf{7.28} & \textbf{5.06} & \textbf{3.43} & 2.13 \\
\bottomrule
\end{tabular}}
\caption{LegalBench-RAG-mini ALL Precision@$K$ at every benchmark cutoff.}
\label{tab:app-lbr-precision}
\end{table}

\begin{table}[h]
\centering
\small
\setlength{\tabcolsep}{3pt}
\resizebox{\columnwidth}{!}{%
\begin{tabular}{lcccc}
\toprule
\textbf{system} & privacy\_qa & contractnli & maud & cuad \\
\midrule
paper best config & 84.2 / 14.4 & 61.7 / 6.6 & 28.3 / 2.6 & 74.7 / 2.0 \\
paper envelope & 84.2 / 14.4 & 86.6 / 16.4 & 31.5 / 3.4 & 75.7 / 9.3 \\
ours: full framework & \textbf{85.2} / \textbf{26.2} & 79.6 / 10.4 & \textbf{41.6} / \textbf{3.5} & \textbf{81.4} / \textbf{16.7} \\
\bottomrule
\end{tabular}}
\caption{LegalBench-RAG-mini per-dataset R@64 / P@1. The largest gain is on the benchmark's hardest sub-dataset (MAUD R@64 $28.3 \to 41.6$); the envelope's contractnli R@64 comes from the naive-chunking configuration, which is substantially stronger at high $K$ on that dataset.}
\label{tab:app-lbr-datasets}
\end{table}

\end{document}